\documentclass[letterpaper]{article} 
\usepackage{aaai2027}  
\usepackage[hyphens]{url}  
\usepackage{graphicx} 
\usepackage{natbib}  
\usepackage{caption} 
\usepackage{array}
\usepackage{booktabs}

\usepackage{xcolor}
\newif\ifsubmissionready
\submissionreadytrue
\makeatletter
\DeclareRobustCommand{\todo}[1]{%
  \ifsubmissionready
    \PackageError{todo}{Unresolved placeholder: \detokenize{#1}}{Resolve
      every \string\todo\space before submission.}%
  \else
    \textcolor{red}{\textbf{[TODO: #1]}}%
    \addtocontents{tdo}{\protect\todoentry{#1}{\thepage}}%
  \fi}
\newcommand{\todoentry}[2]{\par\noindent p.~#2: #1}
\newcommand{\listoftodos}{%
  \ifsubmissionready\else
    \section*{Open TODOs}%
    \@starttoc{tdo}%
  \fi}
\makeatother

\newif\ifanonymous
\anonymousfalse

\title{PQCMigrate-Bench: Can LLM Agents perform Real-World Post-Quantum
Cryptographic Migrations?}
\author{
  Krishna Upadhyay\textsuperscript{\rm 1}\corresponding,
  Daniel Liu\textsuperscript{\rm 1},
  A.B. Siddique\textsuperscript{\rm 2},
  Umar Farooq\textsuperscript{\rm 1}
}
\affiliations{
  \textsuperscript{\rm 1}Louisiana State University, Baton Rouge,
  Louisiana, USA \\
  \textsuperscript{\rm 2}University of Kentucky, Lexington,
  Kentucky, USA \\
  kupadh4@lsu.edu,
  dliu26@lsu.edu,
  ab.siddique@uky.edu,
  ufarooq@lsu.edu
}

\begin{document}

\maketitle

\begin{abstract}
  Software that relies on public-key cryptography must migrate to
  post-quantum cryptography (PQC).
  Migration requires changes to how software generates and encodes
  keys, which algorithms it offers to peers, and how it derives
  shared secrets and produces signatures.
  Because systems upgrade at different times, migrated software must
  remain compatible with peers that still use classical algorithms.
  We present PQCMigrate-Bench, a benchmark of 22 tasks built from
  real-world PQC changes in 17 open-source repositories spanning nine
  programming languages.
  The tasks include bindings to existing PQC libraries, extensions of
  protocols and key formats, and protocol redesigns.
  We evaluate GLM 5.3 Flash and GPT-6.2 Sol under a ReAct-style
  agentic setup, with hidden tests for grading.
  GLM 5.3 Flash resolved 50\% of the tasks and GPT-6.2 Sol resolved 55\%.
  Each migration task involves several components, such as key
  generation, key encoding, encapsulation, and protocol handshakes.
  For error analysis, we evaluate each component separately. GPT-6.2
  Sol passed all tests for 67\% of the components and GLM 5.3 Flash
  passed for 57\%, and most of this difference lies in key
  encapsulation and decapsulation.
  We release the benchmark and agentic harness for future research.

\end{abstract}

\section{Introduction}

Data sent today may still need to stay private for decades. An
attacker can record encrypted traffic today and decrypt it later if a
quantum computer becomes capable of breaking the public-key
cryptography that protected it.
NIST will deprecate the quantum-vulnerable public-key algorithms
after 2030 and disallow them after 2035~\cite{nist2026transition},
and it has standardized ML-KEM for key establishment and ML-DSA and
SLH-DSA for
signatures~\cite{nist2024fips203,nist2024fips204,nist2024fips205}.
Software that relies on public-key cryptography has to migrate to
post-quantum cryptography (PQC).
It also has to stay backward compatible during the migration, because
the systems that communicate with it upgrade at different times.
Since version 10.0, OpenSSH has used the hybrid key exchange
\texttt{mlkem768x25519-sha256} by default. This exchange combines
ML-KEM with classical X25519, and the OpenSSH client still supports
classical key exchanges for older
servers~\cite{openssh2025release100}. LLM agents that edit, build,
and test code in real repositories~\cite{jimenez2024swebench} could
carry out part of this migration, but only if their patches are
correct and backward compatible.

Adding a hybrid key exchange to an SSH client~\cite{rfc10042} changes
what the client offers to the server, how it encodes the messages
they exchange, and how it derives the session key from two shared
secrets. The classical exchange must keep working for servers that
have not upgraded. A build and the existing test suite can leave
these requirements untested. Two copies of a patched library can
agree on a key that another implementation derives differently. A
client can negotiate PQC with an upgraded server and fail to connect
to an older one. The tests that grade a patch therefore determine
which of these problems an evaluation can detect.

Earlier studies of LLMs for PQC migration used paired Python
fragments and local changes in open-source
repositories~\cite{pallares2026empirical}, or signature migration in
two repositories~\cite{campbell2026agentic}. Repository benchmarks
such as SWE-bench grade a patch with tests for the requested change
and tests for regressions~\cite{jimenez2024swebench}, and gaps in
those tests can let incorrect patches
pass~\cite{fujii2026timemachine}. For PQC changes, a test that calls
a new interface cannot run before the interface exists, so test
selection has to distinguish a missing result from a failure. A
single pass or fail verdict also does not show which part of the
change failed or what the agent checked before submitting.

We study whether LLM agents can make backward-compatible PQC
migrations. We build a benchmark from real-world PQC changes, report
baseline results for two models under a ReAct-style agentic
setup~\cite{yao2023react}, and analyze their errors through four
research questions (RQs). \textbf{RQ1.} How many tasks do the agents
resolve, and how does the outcome depend on the scope of the change?
\textbf{RQ2.} Which requirements do unresolved patches violate?
\textbf{RQ3.} What do agents test before they submit, and how does
that evidence compare with the grade? \textbf{RQ4.} Which components
do the patches implement incorrectly, and how precisely can a failed
test be traced to one of them?

\begin{figure*}[t]
  \centering
  \includegraphics[width=\textwidth]{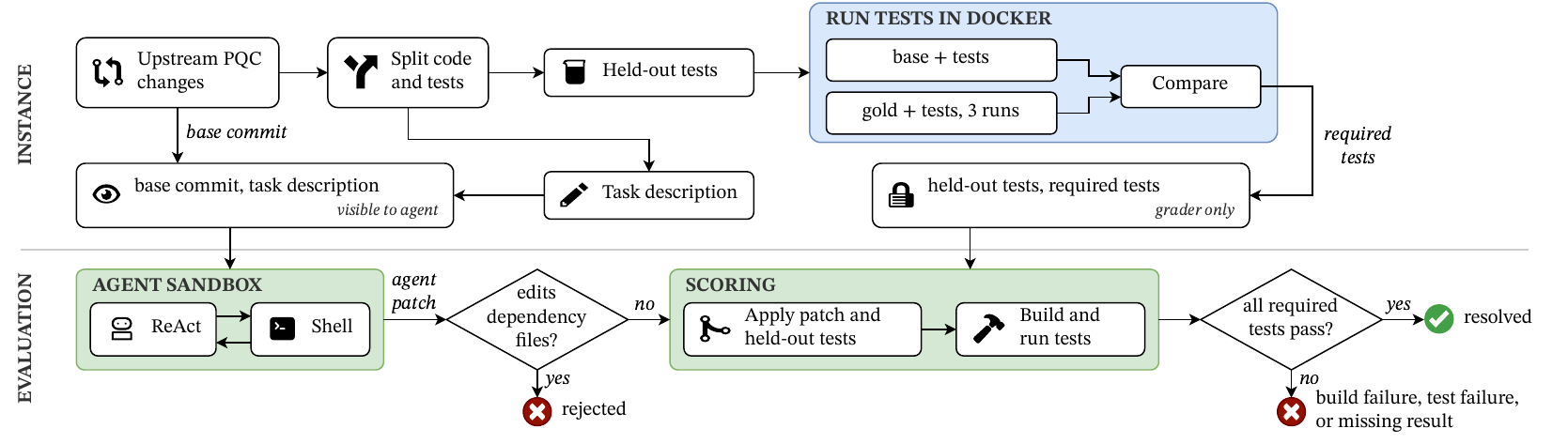}
  \caption{Task construction and grading. The base revision provides
    the starting code, and the gold revision provides the reference
    implementation. We compare test results at these revisions to
  select the required tests. Only the grader receives those tests.}
  \label{fig:process}
\end{figure*}

PQCMigrate-Bench contains 22 tasks built from changes that add or
integrate ML-KEM, ML-DSA, SLH-DSA, or the earlier Kyber and Falcon
schemes in 17 open-source repositories written in nine languages. One
task is a binding that connects an existing implementation to a call
site, seventeen extend a protocol or key format, two redesign part of
a protocol, and two implement a PQC algorithm.
The agent receives the starting checkout without network access, a
description of the requested change, and, where needed, a short
contract test that specifies the expected interface.
Because each task supplies the specification and the dependencies, we
measure how well agents implement a specified change. A separate
grader runs hidden tests. Tests that fail or report no result at the
starting revision and pass on the reference implementation check the
change. Tests that pass at both revisions check for regressions. A
patch resolves a task when all of them pass. For 21 tasks, 78
variants of the reference code each replace one component with a
stub. A test that fails under exactly one stub isolates that
component. We evaluate GLM 5.3 Flash and GPT-6.2 Sol under the same
ReAct-style agent in Inspect AI~\cite{inspectai}.

In the LLM evaluation (RQ1), GPT-6.2 Sol resolved 12 of the 22 tasks
(55\%) and GLM 5.3 Flash resolved 11 (50\%). Both resolved the
binding task and about half of the extensions, and neither resolved a
protocol redesign.
No regression test failed in either run, so every failure came from
the requested change (RQ2).
Four unresolved patches from each agent passed at least 80\% of the
tests for that change. Several failures involved behavior that a test
between two copies of the patched code would not exercise. The
SSH.NET patch from GLM 5.3 Flash derived the hybrid key incorrectly
and failed the exchange with OpenSSH. Five unresolved attempts ended
with passing at least one test (RQ3). For instance, on Skywire,
GPT-6.2 Sol tested a handshake between two updated peers, and its
patch then failed the hidden test of falling back to the classical
exchange for an older peer.
At the component level (RQ4), GPT-6.2 Sol passed all tests for 67\%
of the 75 components and GLM 5.3 Flash for 57\%, with most of the gap
in encapsulation and decapsulation.

This paper makes three contributions.
\begin{itemize}
  \item \textbf{Benchmark.} We build PQCMigrate-Bench, 22 tasks drawn
    from real-world PQC changes in 17 open-source repositories across
    nine languages. Hidden tests check both the requested change and
    existing behavior, and the grader separates missing results from
    failures. We release the benchmark and the agentic harness.
  \item \textbf{Baseline results.} We evaluate GLM 5.3 Flash and
    GPT-6.2 Sol under the ReAct-style agent and analyze what each
    agent tests before it submits the task. Both LLMs managed to
    resolve about half of the tasks.
  \item \textbf{Error analysis.} Using 78 variants of the reference
    code across 21 tasks, each with one component replaced by a stub,
    we score each patch by component. We find that most component
    failures involve more than one component, and that a local test
    between updated peers can pass while fallback to an older peer fails.
\end{itemize}

\section{Benchmark Construction}

We drew the 22 tasks from changes in 17 open-source repositories
where we could recover the starting and reference revisions, reproduce
the build, and test the requested behavior (Figure~\ref{fig:process}).
The tasks span nine languages. Reference patches change between one
and nineteen files, with a median of eight, excluding dependency files.
The set covers ML-KEM, ML-DSA, and SLH-DSA, as well as historical
changes based on Kyber and
Falcon~\cite{bos2017crystals,fouque2018falcon}. Each task
follows the algorithm or
draft targeted by the upstream change. In rPGP, we split one upstream
change into tasks for key encapsulation and two signature schemes. The
later tasks start with the earlier changes applied.

Table~\ref{tab:inventory} lists the requested changes, the tests
required for each, and each model's result. We classify one task as
a binding that connects an
existing implementation to a call site. Seventeen are extensions,
such as adding a key format or a new exchange to an existing
protocol. Two redesign part of a protocol, and two implement a PQC
algorithm. The categories describe the reference change.

\begin{figure*}[t]
  \centering
  \setlength{\fboxsep}{7pt}
  \newsavebox{\promptbox}
  \begin{lrbox}{\promptbox}
    \begin{minipage}[t][112pt][t]{0.45\textwidth}
      \small
      \textbf{Agent prompt}\\[2pt]
      Add \texttt{mlkem768x25519-sha256}.\\[3pt]
      \textit{Contract test excerpt}\par
      \footnotesize
\begin{verbatim}
config := &ssh.ClientConfig{}
config.SetDefaults()
if config.KeyExchanges[0] !=
    "mlkem768x25519-sha256" {
    t.Fatalf("got %q",
        config.KeyExchanges[0])
}
\end{verbatim}
    \end{minipage}
  \end{lrbox}
  \fbox{\usebox{\promptbox}}
  \hspace{0.018\textwidth}
  \fbox{
    \begin{minipage}[t][112pt][t]{0.45\textwidth}
      \small
      \textbf{Held-out grading}\\[2pt]
      The test invokes the hybrid exchange directly and compares the
      client and server results. Both sides use Go's implementation.

      Both submitted patches passed the exchange test and all 305
      regression tests.
  \end{minipage}}
  \caption{The prompt and grading checks for the Go crypto hybrid
  SSH task. The contract excerpt omits the imports and test wrapper.}
  \label{fig:prompt}
\end{figure*}

\subsection{What the Agent Sees}

The task description identifies the behavior to add. When needed,
we supply the required dependency changes in the checkout.
Where an example helps clarify the expected interface, we include
a short contract test in the agent's prompt. We check each example
against the reference implementation. The grader uses a separate
test suite. In Figure~\ref{fig:prompt}, the contract checks that
the new SSH exchange appears first in the default list.

\subsection{Selecting Required Tests}

We take tests from the upstream change and add held-out tests for
ten tasks where the upstream suite leaves behavior uncovered. We
run the suite at the starting revision and retain tests that pass
in all three runs on the reference implementation. Among the
retained tests, failures and absent results at the starting revision
define the tests for the change. Tests that pass at both revisions
check for regressions.

These groups describe what the tests did at the two revisions.
A test can first become runnable because a change introduces an
interface that it calls. It may still check compatibility with an
existing mode. The Skywire fallback test below is one such case.

\begin{table*}[t]
  \centering
  \small
  \caption{The benchmark's whole-task set and each model's result.
    Tests counts the required tests for the change, and each model's
    column gives how many it passed. Bold marks a resolved task.
    B: build failed. N: the test runner produced no results. In both
  cases no required test passed.}
  \label{tab:inventory}
  \begin{tabular}{@{}llrrr@{}}
    \toprule
    Repository & Requested change & Tests & GLM 5.3 Flash & GPT-6.2 Sol \\
    \midrule
    Activeledger & ML-DSA and Falcon identity signatures & 16 &
    \textbf{16} & 15 \\
    Kage & Hybrid recipient encryption & 263 & B & 261 \\
    Apache MINA SSHD & Hybrid ML-KEM key exchanges & 54 & \textbf{54}
    & \textbf{54} \\
    Cisco MLS++ & ML-KEM for Messaging Layer Security & 5 &
    \textbf{5} & \textbf{5} \\
    pdfsign & ML-DSA PDF signing and verification & 405 &
    \textbf{405} & \textbf{405} \\
    age & Hybrid recipient encryption & 245 & 243 & \textbf{245} \\
    Go crypto & ML-DSA for SSH authentication & 541 & 536 & 534 \\
    Go crypto & Hybrid ML-KEM key exchange for SSH & 1 & \textbf{1} &
    \textbf{1} \\
    Keycloak & ML-DSA key support & 80 & \textbf{80} & B \\
    ngchain-js & ML-DSA and SLH-DSA signatures & 31 & 27 & \textbf{31} \\
    OpenSSL & ML-KEM-768 support & 2 & 1 & \textbf{2} \\
    AsyncSSH & Hybrid ML-KEM key exchanges & 19 & \textbf{19} & \textbf{19} \\
    rPGP & Hybrid ML-KEM encryption in OpenPGP & 8 & 2 & 5 \\
    rPGP & Composite ML-DSA signatures in OpenPGP & 15 & 7 & 7 \\
    rPGP & SLH-DSA signatures in OpenPGP & 24 & \textbf{24} & N \\
    rustls & ML-DSA signature verification & 4 & \textbf{4} & \textbf{4} \\
    rustls & Hybrid X25519 and draft Kyber exchange & 7 & \textbf{7}
    & \textbf{7} \\
    PuTTY & ML-KEM implementation and hybrid exchange & 41 & 13 & B \\
    Skywire & ML-KEM in the Noise handshake & 29 & 28 & 28 \\
    SSH.NET & Hybrid X25519 and ML-KEM key exchange & 1 & 0 & \textbf{1} \\
    Xray-core & ML-KEM for VLESS encryption & 50 & 20 & 21 \\
    Xray-core & ML-DSA server certificate verification & 14 &
    \textbf{14} & \textbf{14} \\
    \bottomrule
  \end{tabular}
\end{table*}

\section{Evaluation}

We ran one attempt per model and task using GLM 5.3
Flash~\cite{openrouterglm} and GPT-6.2 Sol~\cite{openroutergpt}. Both
used the same ReAct
agent~\cite{yao2023react} in Inspect AI~\cite{inspectai}, with a shell
and a checkout without upstream history or network access. Both
runs had an effective \$2 API cost cap per task, which no attempt
reached.
GLM used a temperature of zero, and GPT left the temperature
unset. We graded both sets of submissions with the same grader.

The grader prepares dependencies before applying submitted code in a
separate offline container. It discards edits to tests and rejects
patches that edit the prescribed dependency files. A patch resolves
the task if all required tests pass. We distinguish a failed test
from a required test that did not report a result, since neither a
build failure nor an absent report shows how the requested behavior
would have executed.

\paragraph{Component variants.}
For 21 tasks we built 78 variants of the reference code, each
with one part replaced by a stub. A test that reports a failure
under one stub points to that part among the variants where the test
ran. A test that fails under several stubs points to those parts
together. We use reported failures from the whole-task suite for
attribution. Each variant keeps the rest of the reference code
fixed. The agents attempt the whole change, and we use the variants
to interpret their grades.

\paragraph{Agent testing.}
We classify shell calls from the session logs by command. Reads and
searches count as exploration. We also distinguish edits, builds,
test runs, Git commands, and other calls. To count a last test run
as passing, we require a passing outcome, at least one executed
test, and zero reported failures. We inspect selected sessions to
see what their tests covered. Our patterns can miss tests invoked
through scripts.

\section{Results}

\subsection{Baseline Resolution}

GLM 5.3 Flash resolved 11 of 22 tasks and GPT-6.2 Sol resolved 12.
Each resolved the binding task and ten of the seventeen
extensions. Of the two algorithm implementations, GPT resolved
OpenSSL and GLM resolved neither. The protocol redesigns in Skywire and
Xray-core remained unresolved in all four attempts. Each requires
changes to several steps of an existing protocol.

\begin{figure}[!tb]
  \centering
  \includegraphics[width=\columnwidth]{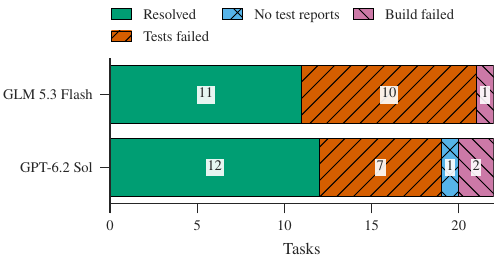}
  \caption{Grades for each model's 22 attempts. The no-report
    category covers attempts where the test runner produced no
  usable results.}
  \label{fig:outcomes}
\end{figure}

\begin{figure}[!tb]
  \centering
  \includegraphics[width=\columnwidth]{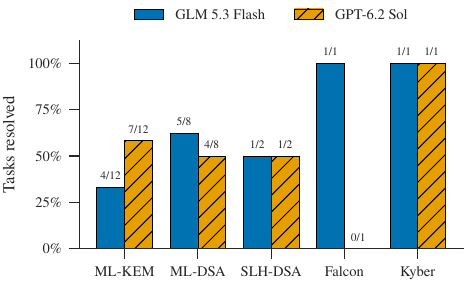}
  \caption{Tasks resolved by the PQC scheme the task asks the
  agent to add. Tasks that add two schemes count under both.}
  \label{fig:by-algorithm}
\end{figure}

GPT resolved seven of the 12 ML-KEM tasks and GLM resolved four
(Figure~\ref{fig:by-algorithm}). For ML-DSA, GLM resolved five of
eight and GPT resolved four. The task counts for Falcon, draft Kyber,
and SLH-DSA are at most two each. The ML-KEM group itself spans
changes as different as calling an existing library in Cisco MLS++
and implementing the algorithm in PuTTY.

Table~\ref{tab:inventory} gives the grades for individual tasks.
GLM alone resolved Keycloak, rPGP's SLH-DSA task, and Activeledger.
GPT alone resolved the SSH.NET
exchange, ngchain-js, OpenSSL, and age. Neither model resolved
rPGP's other two tasks, which add key encapsulation and composite
signatures.

\paragraph{Where the models disagree.}
On the four tasks only GPT resolved, GLM ran its own tests and made
45 to 111 tool calls. Each of its failures traces to the
specification rather than to the build. In SSH.NET it combined the
shared secrets with the wrong hash (described below). In ngchain-js
it left wallet serialization limited
to the classical key, and four round-trip tests failed. In OpenSSL
and age, a held-out internal test and the command-line test script
failed; we did not pin down the cause of either.

On the three tasks only GLM resolved, GPT stopped after 4 to 16 tool
calls and ran no tests. In rPGP it implemented only the algorithm
identifiers named in the contract and stated that its patch did not
cover signing or verification. The other two differences come partly
from the benchmark. The Keycloak contract checks only that a map
named \texttt{PREFIXES} exists. The held-out test reads it from the
same package as a map to byte arrays, and GPT's private map of hex
strings did not compile against it. GPT's Activeledger patch failed
one of 16 tests. That test makes 80 signatures in pure JavaScript
under the test runner's default two-second timeout.

\subsection{What the Tests Reveal}

Of the 21 unresolved attempts, 17 produced a failed test. Three
failed to build, and one
produced no test reports (Figure~\ref{fig:outcomes}). The appendix
lists every unresolved attempt (Figure~\ref{fig:failures}).

Four unresolved submissions per model passed at least 80\% of the
tests for the change (Table~\ref{tab:inventory}). GLM's age
patch passed 243 of 245 and GPT's Kage patch passed 261 of 263.
No reported regression check failed in either run. The remaining
failures can still affect how a patch works with existing peers,
as in the Skywire example below.

\paragraph{A new exchange with an independent peer.}
In SSH.NET, GLM's patch passed all 33 regression tests. Its failure
came from the sole test for the change, which forces the new
hybrid exchange with OpenSSH. The patch hashed the ML-KEM shared
secret with SHA3-256 before combining it, while
\texttt{mlkem768x25519-sha256} hashes the concatenation of the two
shared secrets with SHA-256. GLM's local checks were the existing
key-exchange unit tests, none of which connects to another
implementation. Two copies of the patched library would agree on the
same wrong key.

\paragraph{Missing results after a failed build.}
GLM's Kage patch did not build, which kept all 263 required tests
from reporting results. Treating those
263 missing results as failed assertions would give this one task
more weight than hundreds of executed checks elsewhere. We give
each task one verdict and retain the distinction between missing
results and observed failures for diagnosis.

\subsection{What Agents Test Before Submission}

\begin{figure}[!tb]
  \centering
  \includegraphics[width=\columnwidth]{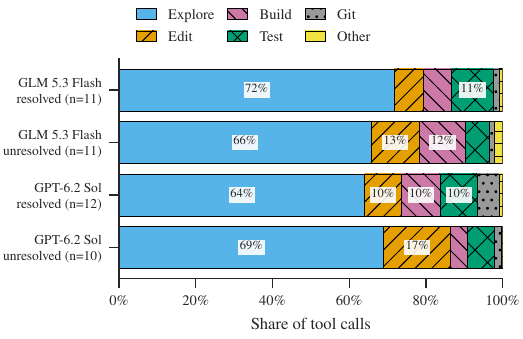}
  \caption{Share of tool calls in each category, pooling calls by
  model and task outcome.}
  \label{fig:trajectory-mix}
\end{figure}

Exploration accounted for 64--72\% of tool calls across the model
and outcome groups (Figure~\ref{fig:trajectory-mix}). Among attempts
with a recognized edit, GLM first edited at call 28.5 at the median,
and GPT at call 7.5. Our command patterns identified no edit in eight
GPT attempts. We identified at least one test command in 19 GLM
attempts and 13 GPT attempts.

\begin{figure*}[!t]
  \centering
  \includegraphics[width=\textwidth]{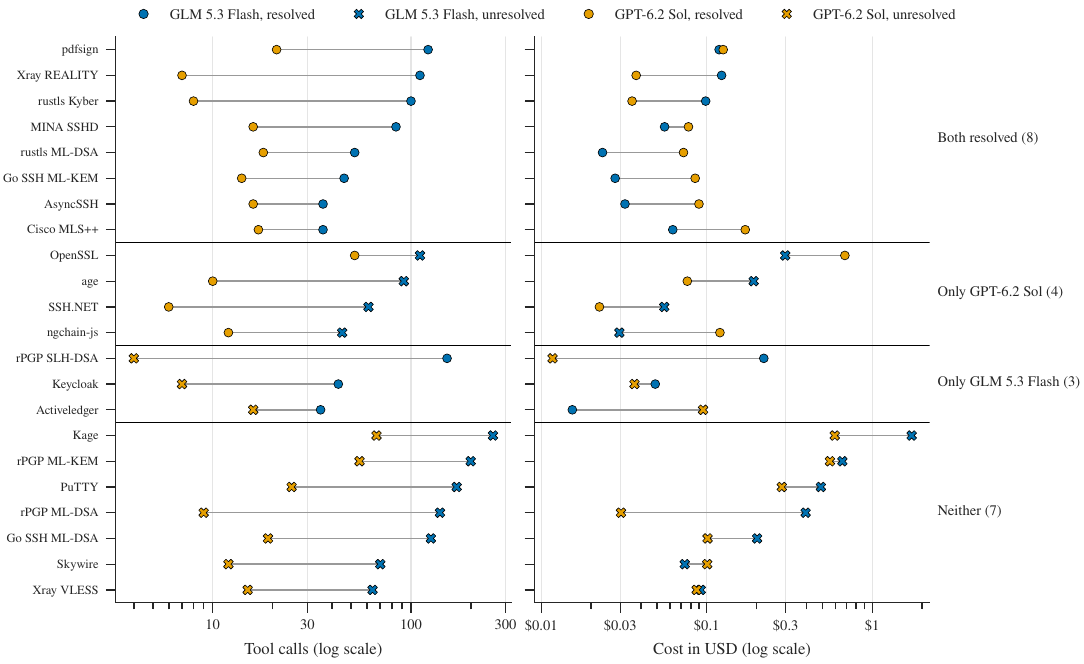}
  \caption{Tool calls and API cost per task. Each row joins the two
    models' attempts on one task. Circles mark resolved attempts and
    crosses unresolved ones. Rows are grouped by which model resolved
  the task. Both axes use logarithmic scales.}
  \label{fig:effort}
\end{figure*}

GLM made more tool calls than GPT on all 22 tasks, a median of 5.5
times as many (Figure~\ref{fig:effort}). Its calls cost less, and it
was still the cheaper attempt on 10 tasks. The gap was widest on the
seven tasks neither model resolved, where GLM made a median of 140 calls
and GPT 19. Over all attempts, GLM made 88 tool calls at the median,
and GPT made 15.5. GLM's median was 111 calls on unresolved
tasks and 52 on resolved tasks, with average API costs of \$0.38
and \$0.08. The GPT medians were 15.5 and 15 calls, with average
costs of \$0.19 and \$0.13. GLM's longest run, on Kage, used 259
calls and produced a patch that failed to build.

Five attempts ended their recorded local testing with a pass and
still failed grading (Table~\ref{tab:local-tests}). Local runs include
both repository tests and tests the agents wrote during an attempt.
To understand what a pass meant, we checked the inputs and
assertions in the recorded commands and compared them with the
requirements exercised by the grader. The appendix counts every
build and test run (Figure~\ref{fig:build-test}).

\begin{table}[!t]
  \centering
  \small
  \caption{Local testing in the agent logs. The last column counts
    attempts whose last recorded test command reported at least one
  passing test and zero failures, and was recorded as successful.}
  \label{tab:local-tests}
  \setlength{\tabcolsep}{3.5pt}
  \begin{tabular}{@{}llrrr@{}}
    \toprule
    Model & Grade & Attempts & \shortstack{Test\\command} &
    \shortstack{Last test\\passed} \\
    \midrule
    GLM 5.3 Flash & Resolved & 11 & 9 & 4 \\
    GLM 5.3 Flash & Unresolved & 11 & 10 & 4 \\
    GPT-6.2 Sol & Resolved & 12 & 7 & 1 \\
    GPT-6.2 Sol & Unresolved & 10 & 6 & 1 \\
    \bottomrule
  \end{tabular}
\end{table}

\paragraph{Skywire.}
GPT's first recorded test command ran the Noise package suite and
reported 32 passes. It then wrote a temporary test to exercise key
encapsulation and a handshake in which both peers run the new code.
The command ran that test on its own, reported a pass, and removed the
temporary file. The held-out run passed 28 of 29 checks. The failed
check simulates an older responder and requires the initiator to fall
back to the classical exchange and continue sending and receiving data.
The local test examined the upgrade path between two updated peers.
The held-out test examined a mixed deployment.

\subsection{Tracing Failures to Components}

Both models failed Go SSH ML-DSA checks that reject malformed
signatures, such as empty, truncated, or extended ones. In the
reference code, those checks failed with the verification stub and
passed with each of the other stubs. A reviewer can start by tracing
how each patch verifies signatures. In Skywire, both patches failed
the check for connecting to
an older peer. That check reported no failure under any reference
stub. It gives a way to reproduce the compatibility problem while
leaving its source open.

\begin{figure*}[!tp]
  \centering
  \includegraphics[width=0.90\textwidth]{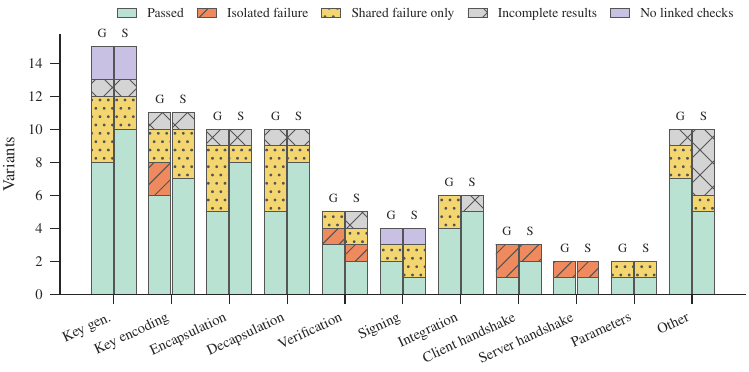}
  \caption{Outcomes by component role. G marks GLM and S marks GPT.
    A pass requires every linked check to pass. An isolated failure
    takes precedence over a shared failure. Incomplete results have
    a missing check and no reported failure. Other groups roles with
  one variant each.}
  \label{fig:component-roles}
\end{figure*}

Among the 17 attempts with a failed test for the change, seven had
at least one failure that pointed to a single component. Thirteen
had a failure linked to several components. Some attempts had
both. A round-trip test can expose a mismatch and leave both
encapsulation and decapsulation as possible sources. For each
operation, only one of the ten tasks with that variant had a test
that isolated it. Every observed failure tied to either operation
also implicated another component (Figure~\ref{fig:component-roles}).
In Xray VLESS, separate checks pointed to the client and server
handshakes in both submissions (Figure~\ref{fig:component-matrix} in
the appendix).
Table~\ref{tab:component-outcomes} in the appendix gives the failures
by task.

Table~\ref{tab:component-passes} compares the models on the same
variants. For key generation, 13 tasks had at least one linked
check. GPT passed every linked check on ten of those tasks and GLM
on eight. The count of 13 includes tasks where a submission had
missing test results. We exclude the three variants that had no
linked checks at all.

\begin{table}[!t]
  \centering
  \small
  \caption{Component pass counts. A pass means every check linked
  to the variant passed on the submitted patch.}
  \label{tab:component-passes}
  \setlength{\tabcolsep}{4pt}
  \begin{tabular}{@{}lrrr@{}}
    \toprule
    Component & \shortstack{Variants\\with checks} & GLM passes & GPT passes \\
    \midrule
    Key generation & 13 & 8 & 10 \\
    Key encoding & 11 & 6 & 7 \\
    Encapsulation & 10 & 5 & 8 \\
    Decapsulation & 10 & 5 & 8 \\
    Signature verification & 5 & 3 & 2 \\
    Signing & 3 & 2 & 1 \\
    Integration & 6 & 4 & 5 \\
    Client handshake & 3 & 1 & 2 \\
    Server handshake & 2 & 1 & 1 \\
    Parameters & 2 & 1 & 1 \\
    Types represented once & 10 & 7 & 5 \\
    \midrule
    Total & 75 & 43 & 50 \\
    \bottomrule
  \end{tabular}
\end{table}

\section{Discussion}

The Go example separates two requirements that are easy to combine
in a task description. The client must offer the hybrid exchange in
the expected order, and both sides must compute the same exchange
result. A test that invokes the exchange directly can establish
agreement while bypassing the client's default offer. Checking
the offer requires an assertion about configuration or a test that
observes negotiation with the defaults. The same principle applies
to a rollout: a test between upgraded peers needs a separate check
for clients and servers that still use the classical mode.

The trajectory and grading evidence can guide where to add test
coverage. In Skywire, the local test exercised a successful
exchange with the new code on both ends. A second public test with
an older peer would give the agent feedback on the missing case.
For a maintainer reviewing the final patch, the held-out failure
already identifies a condition to reproduce. A component label
would only add evidence if the reference variants could isolate
that condition.

\section{Related Work}

Function-level benchmarks such as HumanEval and MBPP grade standalone
functions against unit tests~\cite{chen2021humaneval,austin2021mbpp}.
SWE-bench grades patches for real repository issues using tests for
the requested change and tests for regressions~\cite{jimenez2024swebench}.
We use the same distinction for changes that add PQC. A test for an
added interface may first become runnable after the change, so
missing results at the starting revision are common. For 14 of our
22 tasks, the starting code produced no result for any of the tests
that distinguish it from the reference implementation.
TimeMachine-bench evaluates changes needed after dependency updates
and describes how limited test coverage can admit incorrect
patches~\cite{fujii2026timemachine}. Domain-specific benchmarks adapt
grading to their setting, such as data-science libraries, GPU kernels,
and hardware description
code~\cite{lai2023ds1000,ouyang2025kernelbench,pinckney2024revisiting}.
For PQC, the setting includes peers that still run the classical
protocol.

Pallar\'es de Bonrostro et al. evaluated PQC migration on paired
Python fragments and examined transfer to local changes in
open-source repositories~\cite{pallares2026empirical}. Campbell studied
repository-level signature migration across two repositories and
varied the support given to the model~\cite{campbell2026agentic}. Our tasks
cover signatures, key establishment, and their use in protocols. The
upstream changes supply reference behavior that we can test across
these settings, from loading a key to completing a hybrid handshake.

\section{Limitations}

We chose tasks whose upstream changes, builds, and tests we could
recover. The changes were public and may have been in model
training data. Seven tasks have no recorded tests that pass on both
the starting code and the reference implementation. The repeated
reference runs were part of test selection. We have no recorded
recheck of the complete corpus through the final grading path.
Two grades depend partly on the benchmark. GPT's Activeledger
failure came from a test that makes 80 signatures under a two-second
timeout, and the Keycloak contract omits the type that its held-out
test requires.
Passing the benchmark establishes the tested behavior under the
specified conditions. Broader interoperability, standards
conformance, and resistance to side-channel attacks require
separate evidence.

Each baseline describes one attempt per task with one agent and
supplied task descriptions. Tasks from the same repository or
upstream change can share code and tests. The local tests are
chosen during the attempt, and their coverage varies. The logs
therefore describe the checks the agents selected. They give no
estimate of the effect of adding tests or tool calls.

\section{Conclusion}

Task resolution provides a common measure across repositories.
Explaining a resolution requires naming the behavior the suite
tested. For a hybrid exchange, use checks for the mode selected,
agreement with an independent peer, and any classical fallback
the project promises to preserve.

\ifanonymous\else
\section*{Acknowledgments}
This work was supported by the National Science Foundation (NSF) under
CNS-2540631. Opinions, findings, and conclusions expressed are those of the
authors and do not necessarily reflect NSF views.
\fi

\bibliography{references}

\appendix

\begin{figure*}[!t]
  \centering
  \includegraphics[width=\textwidth]{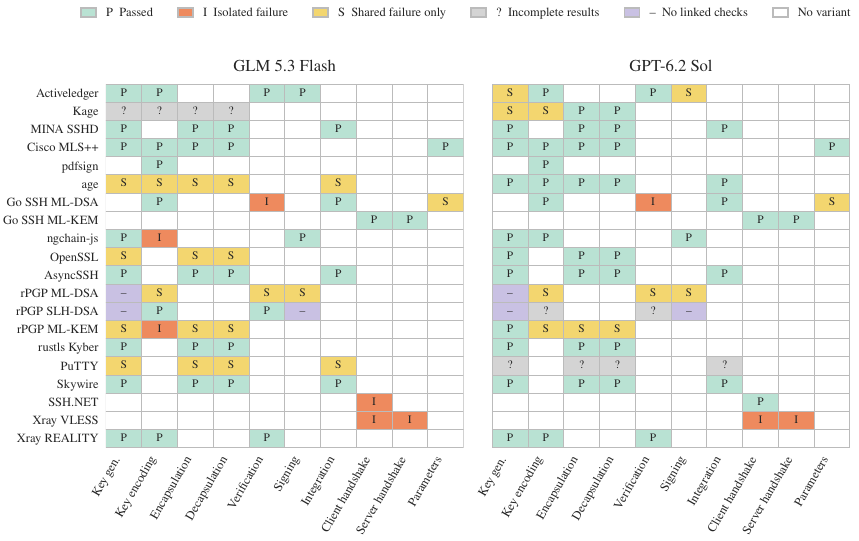}
  \caption{Outcomes by task for roles represented in at least two
    tasks. The tables give pass counts across all roles and list
  failures for the full set of tasks with variants.}
  \label{fig:component-matrix}
\end{figure*}

\begin{figure*}[!t]
  \centering
  \includegraphics[width=\textwidth]{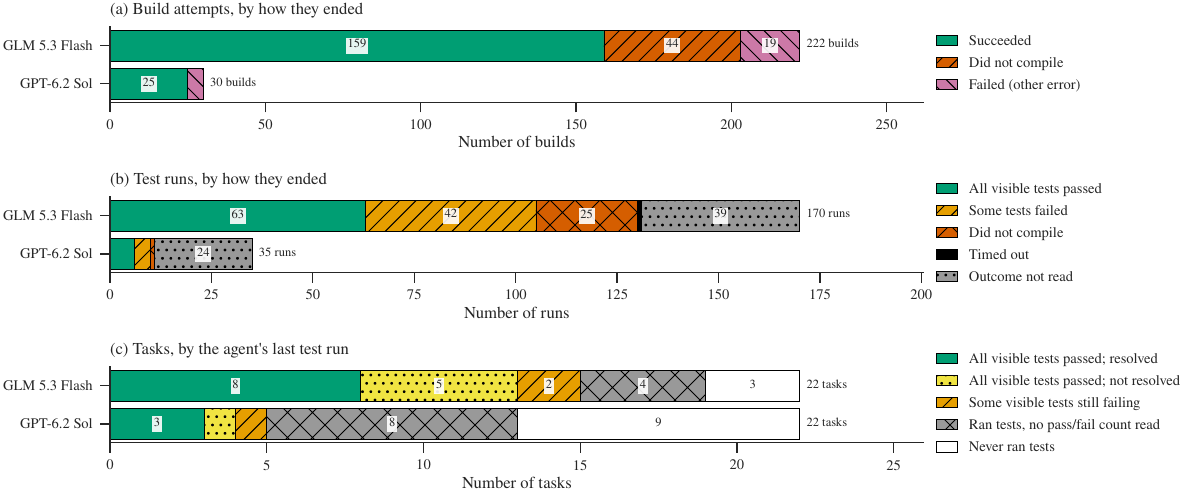}
  \caption{Builds and test runs in the agents' own sandboxes before
    submission. (a) Builds by how they ended. (b) Test runs by how
    they ended. Outcome not read means that the runner printed no
    summary we could parse. (c) Tasks by the agent's last test run
    that reported a count, split by whether the task was then
  resolved.}
  \label{fig:build-test}
\end{figure*}

\begin{table*}[!t]
  \centering
  \footnotesize
  \caption{Component failures in the 21 tasks with variants. Each
    cell describes the model's whole-task submission. \textbf{I}
    marks components isolated by a failed test. \textbf{S} marks
    other components linked to a failure shared by several variants.
    Unassigned marks a failed test with no link to a measured
  variant. Resolved means all required tests passed.}
  \label{tab:component-outcomes}
  \setlength{\tabcolsep}{5pt}
  \renewcommand{\arraystretch}{1.04}
  \begin{tabular}{@{}p{0.165\textwidth}p{0.15\textwidth}
    *{2}{>{\raggedright\arraybackslash}p{0.31\textwidth}}@{}}
    \toprule
    Repository & PQC algorithm & GLM 5.3 Flash & GPT-6.2 Sol \\
    \midrule
    Activeledger & ML-DSA, Falcon & Resolved & \textbf{S} key
    generation, signing \\
    Kage & ML-KEM & Build failed & \textbf{S} key encoding, key generation \\
    Apache MINA SSHD & ML-KEM & Resolved & Resolved \\
    Cisco MLS++ & ML-KEM & Resolved & Resolved \\
    pdfsign & ML-DSA & Resolved & Resolved \\
    age & ML-KEM & \textbf{S} decapsulation, encapsulation,
    integration, key encoding, key generation & Resolved \\
    Go crypto (SSH) & ML-DSA & \textbf{I} verification\par \textbf{S}
    API, parameters & \textbf{I} verification\par \textbf{S} API, parameters \\
    Go crypto (SSH) & ML-KEM & Resolved & Resolved \\
    Keycloak & ML-DSA & Resolved & Build failed \\
    ngchain-js & ML-DSA, \mbox{SLH-DSA} & \textbf{I} key encoding & Resolved \\
    OpenSSL & ML-KEM & \textbf{S} decapsulation, encapsulation, key
    generation & Resolved \\
    AsyncSSH & ML-KEM & Resolved & Resolved \\
    rPGP & ML-DSA & \textbf{S} key encoding, signing, verification &
    \textbf{S} key encoding, signing, verification \\
    rPGP & SLH-DSA & Resolved & No test reports \\
    rPGP & ML-KEM & \textbf{I} key encoding\par \textbf{S}
    decapsulation, encapsulation, key generation\par Unassigned &
    \textbf{S} decapsulation, encapsulation, key encoding\par Unassigned \\
    rustls & Kyber (draft) & Resolved & Resolved \\
    PuTTY & ML-KEM & \textbf{S} SHAKE, decapsulation, encapsulation,
    integration, key generation\par Unassigned & Build failed \\
    Skywire & ML-KEM & Unassigned & Unassigned \\
    SSH.NET & ML-KEM & \textbf{I} client handshake & Resolved \\
    Xray VLESS & ML-KEM & \textbf{I} client handshake, server
    handshake\par Unassigned & \textbf{I} client handshake, server
    handshake\par Unassigned \\
    Xray REALITY & ML-DSA & Resolved & Resolved \\
    \bottomrule
  \end{tabular}
\end{table*}

\begin{table*}[!t]
  \centering
  \small
  \caption{Tasks resolved by one model. Calls are the losing
    attempt's tool calls. The last column gives the losing attempt's
  grade.}
  \label{tab:contrast}
  \setlength{\tabcolsep}{4pt}
  \begin{tabular}{@{}p{0.11\textwidth}p{0.07\textwidth}r
      >{\raggedright\arraybackslash}p{0.53\textwidth}
    >{\raggedright\arraybackslash}p{0.17\textwidth}@{}}
    \toprule
    Task & Resolved by & Calls & Cause in the losing attempt & Grade \\
    \midrule
    rPGP SLH-DSA & GLM & 4 & Added only the algorithm identifiers the
    contract names, and said that signing and verification were not
    covered. Ran no build. & Held-out tests did not compile \\
    Keycloak & GLM & 7 & Made \texttt{PREFIXES} a private map of hex
    strings. The held-out test reads a package-visible map to byte
    arrays; the contract checks only that a map exists. & Build failed, 0/80 \\
    Activeledger & GLM & 16 & No defect found. The failing test makes
    80 signatures under a two-second default timeout. & 15/16 \\
    SSH.NET & GPT & 61 & Hashed the ML-KEM secret with SHA3-256
    before combining it with the X25519 secret. Local checks never
    contacted another implementation. & 0/1 (OpenSSH) \\
    ngchain-js & GPT & 45 & Changed only the crypto module. Wallet
    serialization still wrote and accepted only the classical key. & 27/31 \\
    OpenSSL & GPT & 111 & Its internal ML-KEM interface failed one
    check of the held-out internal test; its own test of that
    interface was discarded as a test file. Exact check not identified. & 1/2 \\
    age & GPT & 92 & Library tests passed; the command-line script
    for hybrid recipients failed. Cause not identified. & 243/245 \\
    \bottomrule
  \end{tabular}
\end{table*}

\begin{figure*}[!t]
  \centering
  \includegraphics[width=\textwidth]{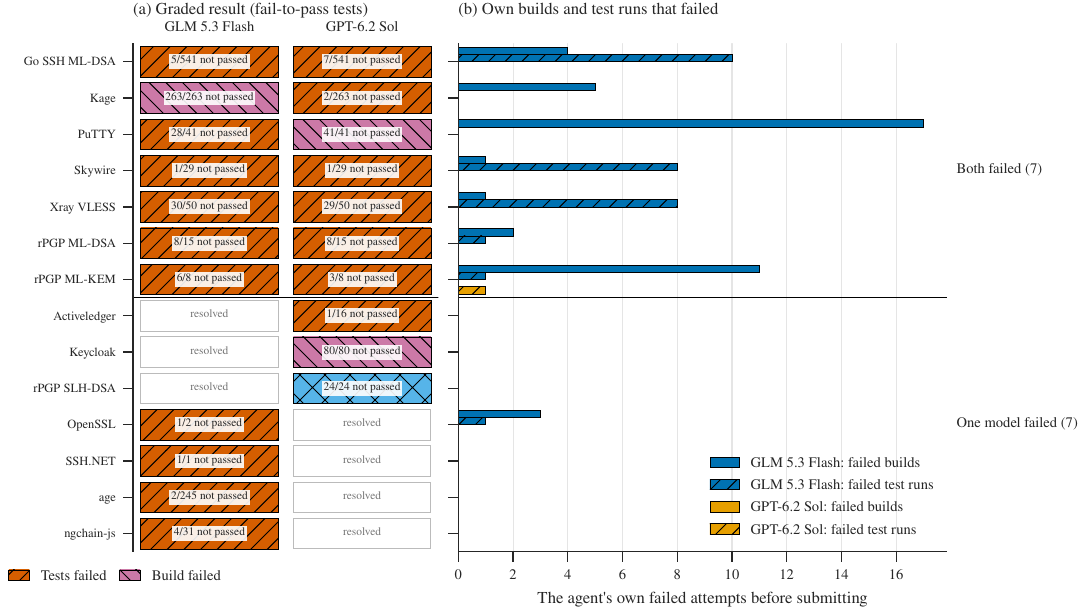}
  \caption{Every unresolved attempt. (a) The grade and the number of
    required tests for the change that did not pass. (b) The agent's
    own failed builds and test runs before submission. Tasks that
  both models failed come first.}
  \label{fig:failures}
\end{figure*}

\section{Appendix: Component Failures by Task}

Table~\ref{tab:component-outcomes} lists the components linked to
failed checks and records where results were missing.
Figure~\ref{fig:component-matrix} shows the same outcomes for the
roles represented in at least two tasks.

\section{Appendix: Builds and Tests in the Agent's Sandbox}

Figure~\ref{fig:build-test} counts every build and test command the
agents ran before submitting, classified by the same command patterns
as Table~\ref{tab:local-tests}. Of GLM's 222 builds, 63 (28\%)
failed, on 15 tasks; of GPT's 30, 5 failed, on two. Of GLM's 170 test
runs, 39 printed no pass or fail count we could read, usually because
the output was cut short; for GPT, 24 of 35 did.

Panel (c) assigns each task to the last test run that reported a
count. By that rule, every visible test passed at the end of 13 GLM
and 4 GPT attempts, of which 5 and 1 were unresolved.
Table~\ref{tab:local-tests} uses the stricter rule that
the last test command itself passed, which gives 4 and 1.

\section{Appendix: Tasks Resolved by One Model}

Table~\ref{tab:contrast} gives the cause behind each task that only
one model resolved, from the saved patches and session logs.

\section{Appendix: Unresolved Attempts}

Figure~\ref{fig:failures} lists all 21 unresolved attempts. Seven
tasks defeated both models. On five of them, both submissions built
and failed tests. Two were near misses: Skywire failed one of 29
tests for both models, and Go SSH ML-DSA 5 and 7 of 541. Others were
far off. Both models failed about 30 of 50
Xray VLESS tests and 8 of 15 rPGP ML-DSA tests.

The failed tests most often cover key handling. Among GLM's 11
unresolved attempts, four each have a failed test linked to key
generation, key encoding, encapsulation, and decapsulation. Among
GPT's 10, three link to key encoding and two each to key generation,
signing, and verification. An attempt with missing results and no failure counts
under no component.

\listoftodos

\end{document}